%% file: paper.tex
\documentclass[11pt]{article}
\usepackage[margin=1in]{geometry}
\usepackage[T1]{fontenc}
\usepackage[utf8]{inputenc}
\usepackage{lmodern}
\usepackage{amsmath,amssymb,amsthm}
\usepackage{booktabs}
\usepackage{listings}
\usepackage{pdflscape}
\usepackage[hidelinks]{hyperref}
\hypersetup{pdftitle={Improved bounds on selecting the i-th largest of n elements for n <= 32},
            pdfauthor={William Pugh}}
\input{tables}

\newtheorem{theorem}{Theorem}
\newtheorem{lemma}[theorem]{Lemma}
\newtheorem{proposition}[theorem]{Proposition}
\newcommand{\V}[2]{V_{#1}(#2)}
\renewcommand{\lg}{\log_2}
\newcommand{\repo}{\url{https://github.com/billpugh/selection-bounds}}
\newcommand{\mapurl}{\url{https://billpugh.github.io/selection-bounds/}}
\title{Improved bounds on selecting the $i$-th largest\\ of $n$ elements for $n \le 32$}
\author{William Pugh\\[2pt]
  {\normalsize Dept.\ of Computer Science, Univ.\ of Maryland}\\
  {\normalsize \texttt{pugh@umd.edu}}}
\date{December 31, 2026}

\begin{document}
\maketitle

\begin{abstract}
Let $\V{i}{n}$ be the number of comparisons needed, in the worst case, to find the $i$-th largest
of $n$ distinct elements. Of the \nCells{} cells with $n \le 32$ and $3 \le i \le \lceil n/2 \rceil$, \nExactBefore{} were
already known exactly, and we improve a bound in \nImproved{} of the others. In \nNewExact{} cells we now
prove the exact value. Of the other improved cells, \nOpenBoth{} have tighter upper and lower bounds, \nOpenUpperOnly{} a tighter upper
bound only and \nOpenLowerOnly{} a tighter lower bound only. For the median the upper bound falls by 8 to 13 comparisons for $n$ from 20 to 30, and
from 88 to 65 at $n = 32$. Every improved upper bound comes from a strategy found by a search program. Each strategy is checked by a short
verifier in Python, printed in this paper, or by a transliteration of it into Rust when the
strategy is too large for Python. Some lower bounds come from an
exhaustive search that writes a refutation, checked by a second short verifier. The rest come
from rules that relate neighboring cells, among them a rule of Sch\"onhage's that Knuth states
without proof, which we prove. We also explain why a conjecture of the 1996 paper by Gasarch,
Kelly and Pugh, that it is never wrong to compare two elements that have not been compared with
anything, is false, and give a weaker form that has no known counterexample. If the weaker form
is true, our exhaustive search gives one more lower bound, $\V{5}{25} \ge 38$, and with it two
more exact values; these are not counted above.
\end{abstract}

\section{Introduction}

How many comparisons are needed to find the $i$-th largest of $n$ elements? The question is an
old one. Knuth \cite[Section~5.3.3]{knuth} traces it to an 1883 essay by Lewis Carroll on how to
award second prize fairly in a tennis tournament, and to Steinhaus, who asked in 1929--30 for the
fewest matches that determine the best two players. We write $\V{i}{n}$ for the number of comparisons that
the best algorithm needs in the worst case, and call $i$ the \emph{rank} of the element sought,
rank 1 being the largest. Finding the $i$-th largest is the
same problem as finding the $i$-th smallest, with every comparison reversed; most of the
earlier work is stated for the largest, as we state it, and some recent work \cite{cremer} for the smallest. It also follows that $\V{i}{n} = \V{n+1-i}{n}$, so it is
enough to consider $i \le \lceil n/2 \rceil$. Ranks 1 and 2 have closed forms: $\V{1}{n} = n-1$ and
$\V{2}{n} = n - 2 + \lceil \lg n \rceil$ \cite{knuth}. For $i \ge 3$ no general formula is known,
and exact values have come from a mixture of hand-built algorithms, adversary arguments and
computer search \cite{eusterbrock,gkp,oksanen,sea,cremer,tangsun}.

Computed tables of exact values stopped near $n = 16$ or 17. Beyond that the best upper bounds
were formulas \cite{kislitsyn,hs,yap,rh,aigner}, apart from one algorithm of \cite{eusterbrock}, a few values from the restricted
searches of \cite{gkp} and one cell settled in \cite{tangsun}, and the gap between the bounds grew quickly: for
the median of 32 elements the cost was known only to lie between 53 and 88.

This paper extends the table to $n = 32$. We call a pair $(n, i)$ a \emph{cell} of the table.
There are \nCells{} cells with $3 \le i \le \lceil n/2 \rceil$ and $n \le 32$. Our contributions are these.

\begin{enumerate}
\item \textbf{A table of bounds for all \nCells{} cells, each entry with its source}
  (Section~\ref{sec:results}). \nExact{} cells are exact, up from \nExactBefore; \nUpperLowered{}
  upper bounds are lower and \nLowerRaised{} lower bounds are higher than before.
\item \textbf{Two search programs whose output is checked by short verifiers.} An upper-bound
  \emph{strategy search} finds a strategy within a given number of comparisons
  (Section~\ref{sec:strategy}); it found \nSearched{} of the \nCells{} upper bounds we report. A lower-bound
  \emph{exhaustive search} shows that no strategy exists within a given number
  (Section~\ref{sec:exhaustive}). Each writes a certificate: the strategy it found, or a
  \emph{refutation}, a file that shows for every position reached why no comparison works. The verifier for strategies is under 200
  lines of plainly written Python (Appendix~\ref{app:verifier}); the verifier for refutations is about 460 lines of
  C++. Nothing in the search programs has to be trusted (Section~\ref{sec:verify}).
\item \textbf{An explanation of why pairing first is not always optimal}
  (Section~\ref{sec:pairing}), and a weaker pairing rule with no known counterexample.
\end{enumerate}

\paragraph{The median.} Many readers care most about the median. Table~\ref{tab:median} gives the
range in which its cost was known to lie before this work, and the range now. The cost was known
exactly up to $n = 15$ \cite{sea}, within 1 at $n = 16$ and within 2 at $n = 17$ \cite{cremer}; our lower bound at $n = 17$ is one higher.
From $n = 18$ on, every upper bound in the table is new. The upper bounds grow from 1.82
comparisons per element at $n = 17$ to 2.03 at $n = 32$. Asymptotically the median is known to
need between $(2+\varepsilon)n$ and $2.95n$ comparisons \cite{dz99,dz01}; a recent preprint \cite{qinsun} claims, for odd $n$, an upper bound of
$2.8752n + O(1)$ and, when $n$ is large enough, a lower bound of $2.32n$. Our figures are for small $n$, where lower-order terms
matter, and do not bear directly on those constants.

\begin{table}[t]
\centering
\begin{tabular}{rcccc}
\toprule
$n$ & Before this work & Now & Upper bound lowered by & Upper bound per element \\
\midrule
\medianRows
\bottomrule
\end{tabular}
\caption{The cost of finding the median of $n$ elements: the known range before this work and
now. For even $n$ the median is rank $n/2$, which costs the same as rank $n/2+1$.}
\label{tab:median}
\end{table}

\paragraph{What can be checked.} Every upper bound found by search is backed by a strategy that
the Python verifier, or a line-by-line transliteration of it into Rust, accepts. Strategies of up
to 100{,}000 positions are stored in the repository that accompanies this paper; larger ones are
regenerated by a recorded command, and the file's SHA-256 is recorded so that a reader can see
they obtain the same strategy we did. Each lower bound is labeled by what it rests on: a
published result, a proved rule, or a refutation file accepted by the verifier. Of the \nNewExact{} newly exact cells, 25 have their upper-bound strategy stored and the
other two, $\V{4}{31}$ and $\V{4}{32}$, have Kislitsyn's formula as their upper bound, so that side
can be checked in minutes; the lower bounds are the heavier side, since six of the seven
refutations have to be regenerated.

The programs, verifiers and certificates are in the repository \repo. An interactive map of
the table, with the history and source of every cell, is at \mapurl. Two data files
from the repository also accompany the arXiv version of this paper as ancillary files:
\texttt{bounds.csv}, with the lower and upper bound of every cell and the source of each, and
\texttt{bounds.json}, with the same cells and, for each searched upper bound, the command that
regenerates its strategy and the SHA-256 of the file, and for each lower bound the rule or search
it comes from.

\section{Background and related work}\label{sec:related}

\paragraph{Formulas.} Kislitsyn \cite{kislitsyn} gave a general upper bound in 1964; his procedure
finds the $i$ largest elements in order, with at most
$n - i + \sum_{n+1-i < j \le n} \lceil \lg j \rceil$ comparisons \cite[Section~5.3.3, (6)]{knuth}.
Hadian and Sobel \cite{hs} improved it for selection to
\[ \V{i}{n} \le n - i + (i-1)\lceil \lg (n-i+2) \rceil , \]
which Yap \cite{yap} and Ramanan and Hyafil \cite{rh} improved for some ranges. On the other
side, Hyafil \cite{hyafil} and Kirkpatrick \cite{kirk74,kirk81} independently gave general lower
bounds; Kirkpatrick's is
\begin{equation}\label{eq:kirk}
 \V{i}{n} \ge n + i - 3 + \sum_{j=0}^{i-2} \left\lceil \lg \frac{n-i+2}{i+j} \right\rceil
   \qquad (n \ge 3i),
\end{equation}
and $\V{i}{n} \ge \lfloor (3n+i+1)/2 \rfloor - 3$ for $2i-1 \le n < 3i$. (Corollary~5.4 of \cite{kirk81} is printed with
$n-i+1$ in the fraction; the definition of $K_t(n)$ on p.~163 of the same paper has $n-i+2$,
which is what follows from his Corollary~5.3 and $\V{i}{n} \ge U_i(n+1) - 1$, where $U_i(n)$ is
the cost of finding the $i$ largest of $n$ elements as a set, and is what we use; for $i = 2$ it is the exact value.) For rank 3 the bounds of Kirkpatrick
\cite{kirk74,kirk13}, Aigner \cite{aigner} and Eusterbrock \cite{eusterbrock} settle most values.
Two later bounds are stronger only for large $n$: that of Bent and John \cite{bj}, from which
the $2n$ lower bound for the median comes, and John's bound for finding the $i$ largest as a set
\cite{john88}, which is also a bound for selection. For $n \le 32$ neither exceeds the lower
bounds above in any cell; at the median John's bound passes Kirkpatrick's only beyond
$n = 128$. Knuth \cite[Section~5.3.3]{knuth} surveys all of this and gives a table for
$n \le 10$.
For upper bounds, Table~\ref{tab:bounds} uses the smaller of each formula at $(n,i)$ and at the
dual rank $(n, n+1-i)$.

\paragraph{Computed tables.} Eusterbrock's computer-assisted search for an adversary at rank 3
\cite{eusterbrock} led to an optimal algorithm for 22 elements. Gasarch, Kelly and Pugh \cite{gkp}
then used minimax search to produce a table covering several ranks: exact values for every rank
through $n = 10$, ranks up to 4 at $n = 11$ and up to 3 at $n = 12$, and upper bounds up to
$n = 20$ from searches limited to a few kinds of comparison. Oksanen \cite{oksanen} completed
every rank through $n = 13$ and most of $n = 14$ and 15. D\"orrer, Gendle, Betz, von Smercek,
Steding and Stober \cite{sea} used a backward search to settle every rank through $n = 15$ and
ranks up to 6 at $n = 16$; they corrected one of Oksanen's values and found the first
counterexample to the pairing conjecture of \cite{gkp}, that comparing two elements not yet
compared with anything is never a mistake (Section~\ref{sec:pairing}). Cremer \cite{cremer} settled $\V{7}{16} =
28$ and $\V{5}{17} = 27$ and lowered five more upper bounds at $n = 16$ and 17, with a
proof-number search; his lower-bound argument and his certificates are checked in Lean. Tang and
Sun \cite{tangsun} refuted a conjecture of Yao's and, among other results, proved $\V{4}{27} = 37$.

Three ideas in this paper are taken from that work. The \emph{counting bound} that both our
programs use to discard positions is Cremer's (Section~\ref{sec:bound}). The \emph{step rule}
below is an exercise in Knuth \cite[exercise 5.3.3--3]{knuth}; \cite{sea} prove it as their transfer
lemma and use it to extend a computed table. And the practice of emitting a certificate that a
separate program checks follows \cite{cremer}, although our verifiers are ordinary short programs,
not formal proofs.

\paragraph{Credit.} Each bound in our table is credited to the earliest published source we know that attains
it. Where a lower bound follows from an earlier result by the rules of Section~\ref{sec:rules}, the
data files name both the result and the rule. We
had found six of the upper bounds for $n = 16$ and 17 earlier in 2026, unpublished; Cremer
published them first and they are credited to him.

\section{Rules that relate neighboring cells}\label{sec:rules}

Three rules carry a bound in one cell to bounds in others. After every new result we apply them
to the whole table until nothing changes.

\paragraph{The step rule.} $\V{i}{n} \ge \V{i}{n-1} + 1$ \cite[exercise 5.3.3--3]{knuth}, \cite{sea}. Read one way it carries a lower
bound up a column; read the other way it carries an upper bound down:
$\V{i}{n-1} \le \V{i}{n} - 1$. With duality it also gives $\V{i}{n} \ge \V{i-1}{n-1} + 1$.

\paragraph{Sch\"onhage's rule.} For $n \ge 5$ and $2 \le i \le n-2$,
\begin{equation}\label{eq:schonhage}
  \V{i}{n} \ge \min\bigl( \V{i}{n-1} + 2,\; \V{i-1}{n-1} + 3,\; \V{i}{n-2} + 3 \bigr).
\end{equation}
Knuth states this in exercise 26 of Section~5.3.3 \cite{knuth}, crediting Sch\"onhage (1974). The
exercise states it for $U_i(n)$, the cost of finding the $i$ largest as a set, and adds that it
holds for $V$ as well; the printed answer gives the adversary for $U$ only. We wrote the argument
out for $V$ (Appendix~\ref{app:schonhage}). By duality the rule can also be read with $i$
replaced by $n+1-i$, and we apply both forms. A companion rule from the same exercise,
$\V{i}{n} \ge 2 + \min(\V{i}{n-1}, \V{i-1}{n-1})$ for $n \ge 3$ and $2 \le i \le n-1$, is applied as
well; it too is stated for $U$, and the appendix proves it for $V$.

No earlier computed table applied these two rules. Without them, \nSchonhageRaised{} of the lower
bounds in Table~\ref{tab:bounds} would be lower, by up to \nSchonhageMax, and \nSchonhageExact{}
cells would not be exact: \schonhageExactList. One of them, $\V{6}{17} = 29$, follows from
published bounds alone: $\V{6}{16} = 27$, $\V{5}{16} = 26$ and $\V{6}{15} = 26$ \cite{sea} give
$\V{6}{17} \ge \min(27+2,\, 26+3,\, 26+3) = 29$, and Cremer \cite{cremer} proved $\V{6}{17} \le 29$.

\paragraph{Kirkpatrick's formula.} The lower bound~(\ref{eq:kirk}) of Section~\ref{sec:related},
with its companion for $2i-1 \le n < 3i$, is a formula and not a relation between cells; we use it as a
lower bound on each cell. For $n = 26$ to 32 it meets Kislitsyn's upper bound, so
$\V{3}{n}$ is exact there; the lower bounds are credited to Kirkpatrick.

\section{The game and a plain exhaustive search}\label{sec:game}

Both of our programs are searches of one game, and both are easiest to understand as changes
to the plainest search of it. This section describes that search.

\paragraph{Positions.} A \emph{position} is a strict partial order $P$ on $n$
elements, the comparisons answered so far with everything that follows from them, together with
a rank $i$ and a \emph{budget} $b$, the number of comparisons still allowed. The algorithm picks
two unordered elements; the adversary picks the answer. A position is \emph{final} if one element is known to be the $i$-th largest, that is, exactly
$i-1$ elements are known to be above it and $n-i$ below. A position with budget $b$ can be
\emph{won} if the algorithm can reach a final position within $b$ comparisons whatever answers
the adversary gives. Put another way, either the position is final, or $b \ge 1$ and some
comparison leads, on both answers, to a position that can be won with budget $b-1$. A
\emph{strategy} within $b$ comparisons names such a comparison for every position that can
arise. We write $V(P, i)$ for the smallest budget with which $P$ can be won, so that $\V{i}{n}$
is $V(P, i)$ for the order on $n$ elements with no relations.

\paragraph{Removing decided elements.} An element with at least $i$ elements above it cannot be
the answer; it is removed. An element with at least $n-i+1$ elements below it cannot be the answer
either; it is removed and $i$ is reduced by one. This is repeated until no element can be
removed. The reduced position can be won with the same budgets as the original
(Lemma~\ref{lem:elim} in Appendix~\ref{app:bound}). Earlier
searches do the same \cite[Section~3]{gkp}, and so do ours: positions are stored after this
reduction, so the number of elements falls as the search goes deeper.

\paragraph{The plain search.} To decide whether a position with budget $b$ can be won: if it is
final, it can. If not and $b = 0$, it cannot. Otherwise take each pair of unordered elements in
turn, and decide in the same way whether both of the positions it leads to can be won with
budget $b-1$; if that holds for some pair the position can be won, and if it holds for none it
cannot. Applied to $n$ unordered elements with budget $b$, this decides whether
$\V{i}{n} \le b$.

\paragraph{The table.} The same position is reached along many paths, so results are kept in a
table. Two positions that differ only in the names of their elements are \emph{isomorphic} and
can be won with the same budgets, as can a position and its dual, in which every relation is
reversed and $i$ becomes $n-i+1$; the table should treat these as one position. A position that
can be won with budget $b$ can be won with any larger budget, and one that cannot be won with
$b$ cannot be won with any smaller.

\paragraph{Two kinds of answer, each with its own certificate.} A search for a strategy
within $b$ comparisons ends in one of two ways. If the search succeeds, the comparisons it chose
form a strategy. A strategy is not a list of comparisons to make in order: it names the
comparison to make at the starting position, and then, for each answer the adversary may give,
the comparison to make at the position that answer leads to, and so on until a final position is
reached. So it is a tree of positions, or a graph once positions reached in several ways are
shared. It can be written out and checked without the search. If it
fails after trying every pair at every position, then $\V{i}{n} > b$, and what can be written
out is the reason each position failed. Section~\ref{sec:verify} describes both kinds of file
and their verifiers.

As it stands, the plain search is far too slow for anything but small problems whose values
are already known exactly. The lower-bound search of
Section~\ref{sec:exhaustive} leaves out only work that cannot change the answer, so its failure
still proves $\V{i}{n} > b$. The upper-bound search of Section~\ref{sec:strategy} goes further
and leaves out work that might have led to a strategy; it is much faster, but when it fails
that does not mean that no strategy exists. Before either, Section~\ref{sec:pairing} looks at an old idea for shrinking
the search that both programs use: fixing the first comparisons.

\section{Why pairing first is not always optimal}\label{sec:pairing}

The 1996 paper \cite[Section~4.1]{gkp} conjectured that if two elements have not yet been compared
with anything, comparing them with each other is at least as good as any other comparison.
D\"orrer et al.\ \cite{sea} found the first counterexample: $\V{5}{12} = 19$, while a strategy
that always pairs such elements needs 20: after six pairs, no strategy finishes in the 13
comparisons that remain. They gave the numbers and no explanation.

\paragraph{The explanation.} Call an element of a position \emph{fresh} if the position relates it to nothing: it has
not been compared, or every element it was compared with has since been removed
(Section~\ref{sec:game}). A fresh element has two uses: as half of a pair, or as a probe into
a structure that already exists. For the 5th largest of 12, an optimal strategy pairs ten
elements and holds two back. On many sequences of answers the two are never needed as probes.
But after some sequences the strategy has to compare one of them with a well-chosen element of
the structure built from the other ten; in the strategy we examined, of 99 positions, this
happens in one. There, whichever way the comparison goes, two elements are removed at once, and
an exhaustive calculation shows that the only optimal comparisons at that position are those
between that element and one of the two held back. On
the way to that position, comparing the two held-back elements with each other gains nothing: the
position with the pair needs exactly as many further comparisons as the position without it. This
shows how the last pair can be worth nothing. It is one position in one strategy, and does not
by itself show that every strategy that pairs everything loses a comparison; that is the
exhaustive result above.

Early in the game there is little to probe, which is what makes pairing first a natural guess.

\paragraph{A second failure.} $\V{4}{22} = 31$, but a strategy that begins by pairing all 22
elements needs 32 comparisons in all: the 11 that form the pairs and 21 more.

\paragraph{The weaker pairing rule.} ``In a position with at least three fresh elements, some optimal strategy begins by comparing two of them.'' Like
the conjecture of \cite{gkp}, it is meant of every position, not only of the opening. In both
failures, stopping one pair early costs nothing: with five pairs and two single elements
$\V{5}{12}$ is reached in 19, and with ten pairs and two single elements $\V{4}{22}$ is reached in
31. Both failures have even $n$; with odd $n$ pairing leaves one element over anyway. We know no
counterexample to the weaker rule.

Assuming the rule greatly reduces the work of an exhaustive search for a lower bound, because
at every position with three or more fresh elements only one comparison has to be tried. For the
three new lower bounds that we confirmed both ways, the search without the rule
visited 5 to 10 times as many positions and, in the two timed on the same machine, took 9 and 14 times as long
(Section~\ref{sec:exhaustive}). For $\V{5}{25}$ the difference decides what we can prove. A
search restricted by the rule finds no strategy within 37 comparisons, in 96 million positions
and under three hours; the same search without the rule ran for 39 hours, using 103~GB of memory, without finishing, and we stopped it.
So if the rule is true, two more cells of our table are exact: with our upper bounds,
$\V{5}{25} = 38$ and, by the step rule, $\V{5}{26} = 39$. We do not count these as results:
the table has $37 \le \V{5}{25} \le 38$ and $38 \le \V{5}{26} \le 39$.

\section{The lower-bound exhaustive search}\label{sec:exhaustive}

The exhaustive search is the plain search of Section~\ref{sec:game}: it asks whether
$\V{i}{n} \le b$ and considers \emph{every} pair of unordered elements at every position it
expands. What it adds is a lower bound on the comparisons a position needs, which lets it
refuse most positions without searching them.

\paragraph{The counting bound.}\label{sec:bound} An \emph{up-set} is a set of elements that contains everything
above each of its members. For an up-set $L$ of size $i-1$, let $b(L)$ be one less than the
number of maximal elements of its complement. For an up-set $A$ of size $i$, let $a(A)$ be one
less than the number of minimal elements of $A$. Cremer's bound \cite{cremer} is
\[ \Phi^* = \sum_{L} \bigl(2^{b(L)} - b(L) - 1\bigr) + \sum_{A} 2^{a(A)}, \qquad
   V(P, i) \ge \lceil \lg \Phi^* \rceil . \]
A position whose $\Phi^*$ exceeds $2^b$ cannot be won. Cremer's second bound, called KEY, is
\[ \mathrm{KEY} = \max_{L,\,e} \bigl( a(L \cup \{e\}) + b(L) \bigr), \qquad V(P, i) \ge \mathrm{KEY}, \]
the maximum being over up-sets $L$ of size $i-1$ and maximal elements $e$ of the complement of
$L$. It says that if $e$ is the answer and $L$ the set above it, each other minimal element of
$L \cup \{e\}$ must still win a comparison and each other maximal element of the complement
must still lose one. $\Phi^*$ is the stronger bound while many answers remain possible, and KEY
when few do. Cremer states both for the $i$-th smallest, with
down-sets where we have up-sets; they are the same bounds with the order reversed. He proves both in Lean; Appendix~\ref{app:bound} gives a direct proof of both,
so that this paper can be read on its own.

The exhaustive search leaves work out in four ways only, none of which can change the answer.
\begin{itemize}
\item \emph{The bound.} A position is not expanded if Cremer's bound,
  $\max(\lceil \lg \Phi^* \rceil, \mathrm{KEY})$, exceeds its budget, and a comparison is not
  tried if the bound of either outcome exceeds the budget less one.
\item \emph{Ranks 1 and 2,} and their duals, are decided directly
  (Proposition~\ref{prop:rank2}).
\item \emph{The table.} A position already won within the budget is won; a position that
  already failed at the same budget, with every comparison tried, fails.
\item \emph{Duplicates.} Of the comparisons at a position that lead to the same unordered pair
  of outcomes, one is tried. A comparison is abandoned as soon as one outcome fails.
\end{itemize}
The table and the duplicate test use a 128-bit digest of an exact canonical form, so isomorphic
positions share a key. If a search runs to the end and finds no strategy within $b$
comparisons then $\V{i}{n} > b$, provided the program is correct and no two positions that are
not isomorphic shared a digest. We do not ask the reader to accept either: the bounds we report rest on the
refutation files below, and an accepted refutation proves $\V{i}{n} > b$ whatever the search did.

\paragraph{The bound for every comparison at once.} The search wants the bound not for the
position in hand but for each position a comparison could lead to: for $n$ elements, up to
$n(n-1)$ of them. Computing $\Phi^*$ separately for each is the dominant cost. Adding one
relation $u > v$ to a position changes its up-sets in a simple way: some are lost, and for
the others $b(L)$ or $a(A)$ either stays the same or falls by one, according to where $u$ and
$v$ lie (Lemma~\ref{lem:terms} in Appendix~\ref{app:bound}). So one enumeration of the up-sets
of $P$ serves for every comparison. During the enumeration each up-set adds its term to the entries $(u,v)$ of an
$n \times n$ table that it affects; these entries form a few rectangles, so they are added a row at a time. On positions sampled
from play at $n = 18$, $i = 9$ this was about 90 times faster than computing the bound of each
child separately, and 72 to 87 times faster than doing so but stopping each as soon as it
exceeds the budget; it gives exactly the same numbers. Removing decided elements does not change
$\Phi^*$ (Lemma~\ref{lem:elim}), so the values are also those of the reduced children.

\paragraph{Which outcome first.} A comparison fails as soon as one of its two outcomes cannot be
won. The search therefore tries first the outcome with the larger $\Phi^*$, the one that looks
better for the adversary, and tries the other only if the first can be won. In a search that
fails, this choice is nearly always right: in the search for $\V{4}{23} > 32$ the outcome tried
first was a failing one for all but 0.09\% of the comparisons, and the positions visited under
the others were 0.5\% of the total.

\paragraph{Refutation files.} A failed exhaustive search can be written out. The file has one
line per refuted position. For every unordered pair $\{u,v\}$ of the position, either the line
names an outcome, the refuted position it leads to, and the relabeling that shows the two are
the same; or it names nothing, and then one outcome must be ruled out by $\Phi^*$ or KEY, which
the verifier recomputes from the definitions. So every pair is covered, and only some are
listed. The files are still large, 6.6~MB to 67~GB.

\paragraph{The weaker pairing rule as an option.} If the weaker pairing rule of Section~\ref{sec:pairing} is true, a search need
try no other comparison while three or more fresh elements remain. The exhaustive search has
this as an option; it applies the rule at any position in which three or more of the remaining
elements are related to nothing. We tried it on 20 exact cells with $n = 12$ to 16, with a time limit. It changed no value: in 19
the strategy at the exact value was found under the rule, and one search did not finish with or
without it. In the 13 cells where both searches one below the exact value finished, the rule
visited 1.9 to 11 times fewer positions. A search that finds no strategy under the rule gives a lower
bound only if the rule is true, so such bounds are kept out of the table. We use the rule as a
cheap first test. Our procedure for a new lower bound is now to search under the rule first; only if that
search ends with no strategy do we repeat it with no assumption, which is the search that
counts. Four such searches for new bounds have ended with no strategy. Three suggested
$\V{5}{21} \ge 33$, $\V{5}{22} \ge 34$ and $\V{4}{28} \ge 39$; all three were then confirmed by a
search with no assumption, 5 to 10 times larger, and all three cells are exact. The fourth
found no strategy for $\V{5}{25}$ within 37 after 96 million positions; the search with no
assumption did not finish in 39 hours and was stopped. The refutation verifier has an option to
assume the rule (Section~\ref{sec:verify}). With it, the verifier accepts the refutation written by
this fourth search (85 million positions, 26~GB), so the conditional bound $\V{5}{25} \ge 38$ rests on the verifier and the rule,
not on the search program. No bound in Table~\ref{tab:bounds} depends on the weaker rule.

\paragraph{Results.} Seven lower bounds come from exhaustive search: $\V{5}{18} \ge 29$,
$\V{4}{19} \ge 28$, $\V{5}{21} \ge 33$, $\V{5}{22} \ge 34$, $\V{3}{23} \ge 30$, $\V{4}{23} \ge 33$
and $\V{4}{28} \ge 39$. For each, a refutation file was written and accepted by the verifier
(Table~\ref{tab:refutations}). $\V{4}{19} \ge 28$ was first obtained by running Cremer's
published solver, unchanged, until it exhausted the budget, and the same solver also gives
$\V{5}{18} \ge 29$; he built it for upper bounds, and used this way it leaves no checkable proof.

\begin{table}[t]
\centering
\begin{tabular}{lrr}
\toprule
Refuted & Positions & File size \\
\midrule
$\V{3}{23} \le 29$ & 6{,}737 & 6.6 MB \\
$\V{4}{19} \le 27$ & 197{,}760 & 90 MB \\
$\V{4}{23} \le 32$ & 2{,}518{,}574 & 1.4 GB \\
$\V{5}{18} \le 28$ & 22{,}558{,}558 & 7.6 GB \\
$\V{4}{28} \le 38$ & 15{,}967{,}530 & 14.7 GB \\
$\V{5}{22} \le 33$ & 56{,}439{,}869 & 28.3 GB \\
$\V{5}{21} \le 32$ & 157{,}888{,}237 & 67.0 GB \\
\bottomrule
\end{tabular}
\caption{Refutation files accepted by the verifier. Only the first is stored; the repository
gives the command and the SHA-256 for each.}
\label{tab:refutations}
\end{table}

\section{The upper-bound strategy search}\label{sec:strategy}

The upper-bound search looks for a strategy for $\V{i}{n}$ within $b$ comparisons, and writes
the strategy to a file if it finds one. The search is \emph{incomplete}: when it finds no
strategy, that does not mean that none exists. Giving up completeness lets it leave out far
more of the search than the exhaustive search can, which makes both successful and unsuccessful
searches faster.

\paragraph{What it keeps from the exhaustive search.} The strategy search starts from the same
search and gives up exactness for speed. It removes decided elements, decides ranks 1 and 2
directly, computes $\Phi^*$ for every comparison at once, and tries the outcome with the larger $\Phi^*$ first, as the exhaustive search does (its own code for the bound also
reuses sums along the enumeration tree). It
does not use KEY, which would rule out little that the search does not already avoid: in the ten
searches where we tried refusing positions whose KEY exceeds the budget, with and without the give-up rule described below, the
number of positions searched fell by about 1\% at most. Where the exhaustive search identifies
positions and duplicate comparisons exactly, the strategy search uses faster tests that can be
wrong, described below. And at each position it tries only a few comparisons. The two are
separate programs.

\paragraph{The search.} It is a depth-first search of the game. At a position with budget $b$ it
computes $\Phi^*$ for both outcomes of every comparison (Section~\ref{sec:bound}) and keeps the
comparisons for which both are at most $2^{b-1}$, less a margin described below. It orders them,
and tries the best $w$ in turn. A comparison succeeds if both outcomes, with budget $b-1$, can be
won. The \emph{width} $w$ is a parameter of the search, like the budget: each recorded search
states the range of widths it was given, which ends at 10 or less. A search that fails at one width may be repeated
at a larger one, but a small width is not always the quick one: a search at too small a width can
run far longer before it fails than the successful search at the right width.

\paragraph{The table.} Results are kept in a hash table with 8 bytes per position: a tag, the
smallest budget at which the position was won, and a budget and width at which it
failed. The key is a 64-bit hash that is the same for isomorphic positions and for a position
and its dual. It is computed by \emph{color refinement}: every element starts with a color
computed from how many elements are above and below it and how many of those it shares with each
other element, and three times over each element's color is replaced by a hash of its own color and the colors of the elements above and below it.
Elements that an isomorphism maps to each other always get the same color; the converse can
fail, so the hash is not a canonical form: two different
positions can share a hash. This cannot produce a false bound, because the bound rests on the
strategy file and the verifier, which tests isomorphism exactly.

\paragraph{Ordering comparisons.} Every comparison that passes the bound gets a \emph{score},
lower being better: $\lg C$ for its worse outcome, where $C$ is the number of pairs (answer, set
of the $i-1$ elements above it) still possible. $C$ is the sum, over up-sets $A$ of size $i$,
of the number of minimal elements of $A$. Once one comparison has been tried, those whose score is more than 0.5 above the best
are dropped. The rest are tried with symmetric comparisons first, and in order of score within
the symmetric ones and within the others.

Call a comparison \emph{symmetric} if some
  automorphism of the position exchanges its two elements. Its two outcomes are then isomorphic,
  so only one of them has to be searched: the second is found in the table. A symmetric
  comparison that works therefore costs about half as much to establish, and the strategy below
  it has about half as many positions. The search treats a comparison as symmetric when its two
  elements have the same color. That is a cheap test and not a proof: equal colors alone never suffice to accept a
  comparison, and each outcome is examined on its own. A wrong test cannot lead to a wrong strategy; it can cost time, or at a
  given width put a poor comparison ahead of one that would have worked. It is rarely wrong. In the
  \nStored{} stored strategies, 1.29 million positions, there are 2{,}662{,}492 unordered pairs
  of elements with the same color, and in every one the two outcomes are isomorphic. In the
  other direction, of the 76 million pairs with different colors, 1{,}021 have isomorphic
  outcomes all the same.

At most $8w$ classes of comparison are looked at, a class being the comparisons whose elements
have the same pair of colors and are, or are not, in the same component, and a comparison is skipped if its class has already been tried or
if its two outcomes have the same hashes as those of one already tried; these too are
heuristics.

This ordering matters a great deal. An alternative that we tried is to order comparisons by a
score computed from $\Phi^*$ of the two outcomes, which the search already has, with no first key.
It is not as good. Table~\ref{tab:symmetric} compares the two on four bounds: strategies are 2.4
to 7.1 times smaller with the ordering we use, and the search visits 2.6 to 6.9 times fewer
positions. Neither key does it alone: with the count as the score but without symmetric
comparisons first, the strategy for $\V{10}{24} \le 46$ is more than twice as large as with the
ordering by $\Phi^*$.

\begin{table}[t]
\centering
\begin{tabular}{lrrrr}
\toprule
 & \multicolumn{2}{c}{By $\Phi^*$} & \multicolumn{2}{c}{Symmetric first, then count} \\
Bound & Strategy & Searched & Strategy & Searched \\
\midrule
$\V{9}{18} \le 33$, $w = 3$ & 5{,}003 & 21{,}187 & 2{,}060 & 8{,}293 \\
$\V{11}{22} \le 43$, $w = 2$ & 208{,}425 & 220{,}482 & 47{,}221 & 52{,}059 \\
$\V{11}{23} \le 45$, $w = 2$ & 694{,}669 & 778{,}031 & 97{,}741 & 113{,}273 \\
$\V{10}{24} \le 46$, $w = 2$ & 237{,}051 & 310{,}067 & 58{,}184 & 88{,}194 \\
\bottomrule
\end{tabular}
\caption{Positions in the strategy, and positions searched, for the same bound and width under
the ordering by $\Phi^*$ and the one we use, all other settings being the defaults (the ordering
by $\Phi^*$ is \texttt{CNT=0 SYM=0 C=-.6}). Every strategy was accepted by a verifier.}
\label{tab:symmetric}
\end{table}

\paragraph{The give-up rule.} The \emph{slack} of a position is $b - \lg \Phi^*$, the room
between the budget and the counting bound. In positions that were won in earlier searches the
slack is rarely small, and how small depends on $b$, on $n$ and on how close the rank is to the
median. We fitted a linear function of these to the low end of the observed slack. The search
gives up on a position whose slack is below the fitted value minus a margin, and it asks for a
small extra margin, growing with $b$, when testing the two outcomes of a comparison.

This rule is a heuristic and we make no claim for it beyond the results. It decides which
strategies the search finds and how long it takes. It cannot make a wrong strategy pass the
verifier. It helps most on the large searches, where it is what keeps them small. It can hurt
where the bound sought is the exact value or close to it, and at low ranks, because there the
positions of a winning strategy have little slack and the rule gives up on them. So every search
is first run with the rule. If it ends having tried every comparison it was willing to try, it
is run again without the rule and without the cut on scores; if it was stopped by its time
limit or by a full table, it is not, since we expect it would only be larger without the rule.
\nGiveUpOff{} of the \nSearched{} recorded searches needed the second run, \nGiveUpOffLow{} of
them at ranks up to 5; each record says which it was.

\paragraph{The opening.} In a position where every element is related to at most one other, the search applies
the weaker pairing rule of Section~\ref{sec:pairing} in place of the ordering: as long as three
or more elements are fresh, it compares two of them and tries nothing else.
For even $n$ it therefore stops when only two such elements remain, and for odd $n$ when one
does. The bound is expensive in these positions and does not distinguish one pairing from
another. Nothing rests on the rule being true: a wrong opening can only make the search fail.

\paragraph{Writing the strategy.} After a successful search the strategy is written breadth-first
from the starting position. For each position the writer picks a comparison whose two outcomes
are recorded as won, preferring outcomes already in the file. Two positions share a line only if
they have the same budget and the same 128-bit digest of their canonical form; the verifier
checks the isomorphism itself. As with every other choice the search makes, an error here could only produce a
file that the verifier rejects. If the table has lost an entry, the writer searches that position again.
With one thread, as in every recorded search, the search and the writer are deterministic: the same command writes the same file, so a reader
who regenerates a strategy can compare its SHA-256 with the one we recorded.

\paragraph{Cost.} Most cells take seconds. Table~\ref{tab:largest} lists the largest strategies.
Regenerating all \nSearched{} takes about \cpuHoursAll{} CPU-hours.

\begin{table}[t]
\centering
\begin{tabular}{lrr}
\toprule
Bound & Positions in the strategy & Hours to regenerate \\
\midrule
\largestRows
\bottomrule
\end{tabular}
\caption{The largest strategies. Times are for search and writing together, on one processor core.}
\label{tab:largest}
\end{table}

\section{Certificates and verifiers}\label{sec:verify}

\paragraph{The strategy file.} One line per position: an identifier, $n$, $i$, the budget, and
for each element a mask of the elements known to be smaller. Then either the word
\texttt{solved}, or the two elements to compare and the identifiers of the positions to go to for
each answer.

\paragraph{The verifier.} Appendix~\ref{app:verifier} prints it in full. It checks, for every
line:
\begin{itemize}
\item no identifier is used twice, and the position with identifier 0 has the $n$, $i$ and
  budget claimed, and no relations;
\item the masks are a strict partial order;
\item a position marked solved has one element and rank 1;
\item any other position names two different, unordered elements, and has budget at least 1;
\item for each answer, the position named has budget exactly one less, and is isomorphic to the
  position that the answer leads to after closing under transitivity and removing decided
  elements.
\end{itemize}

\begin{theorem}
If the verifier accepts a file for $(n, i, b)$, then $\V{i}{n} \le b$.
\end{theorem}
\begin{proof}[Proof sketch]
By induction on the budget, every position in an accepted file can be won within its budget. A
solved position has one element left, which is the answer, because each removal of a decided
element preserved the identity of the answer. For any other position, the comparison named is
legal; whichever answer the adversary gives, the resulting order is the one the verifier
computed, the removals it made are sound, and the resulting position is isomorphic to one in the
file with budget one less, which can be won by induction. The first position is the problem
itself, the position with identifier 0. The full argument is in the repository.
\end{proof}

Budgets strictly decrease along every reference, so a file cannot justify a position by a cycle.

\paragraph{Large strategies.} The Python verifier needs about ten minutes per million positions,
and the largest strategy has 78 million. For the large ones we use a transliteration of it
into Rust, written function by function with each Python statement quoted above the Rust that
stands for it. A note in the repository sets the two side by side and argues that the Rust
accepts only files that the Python would accept given enough time and memory; where they differ, in reading the file, the Rust is
the stricter. Tests confirm that the two give the same verdict on valid files and on 1{,}100
files corrupted in one place. Of the \nSearched{} recorded strategies, the Python
verifier accepted the \nStored{} that have up to 100{,}000 positions, and the transliteration
accepted the other \nRegenerated.

\paragraph{The refutation verifier.} It is about 460 lines of C++, written to be read, and shares
no code with the search.
For every line it checks that the order is a strict partial order and is not already solved, and
that, if its budget is not 0, every unordered pair is covered in one of the two ways described in
Section~\ref{sec:exhaustive}. It relies on the two bounds $\Phi^*$ and KEY, which Cremer proved in
Lean and which are proved again in Appendix~\ref{app:bound}, and on the soundness of removing
decided elements (Lemma~\ref{lem:elim}). Given the option \texttt{pairing}, at a position with three or more fresh elements it asks only
that the pair of the two lowest-numbered fresh elements be covered, and it reports the bound as
holding if the weaker pairing rule is true. Without the option it asks that every incomparable pair
be covered, and so rejects any file that needs the rule.

\paragraph{What is and is not claimed.} Our verifiers are short programs, meant to be read. They
are not formal proofs; Cremer's work \cite{cremer} goes further in that respect.

\section{Results}\label{sec:results}

Table~\ref{tab:bounds} gives the bounds for every cell; the same table, with the source of
every bound, is in the files \texttt{data/bounds.csv} and \texttt{data/bounds.json} of the
repository (Section~\ref{sec:repro}). Table~\ref{tab:history} shows how the
number of exact cells has grown.

\begin{table}[t]
\centering
\begin{tabular}{lrr}
\toprule
After & Cells exact & Change \\
\midrule
\historyRows
\bottomrule
\end{tabular}
\caption{Exact cells among the \nCells{} with $3 \le i \le \lceil n/2 \rceil$ and $n \le 32$.
The step rule is applied at every step from 2025 on, as those papers applied it; Sch\"onhage's
rules are applied only in the last row.}
\label{tab:history}
\end{table}

\paragraph{Newly exact.} \newExactList.

In nine of these cells both bounds are ours: $\V{6}{19}$, $\V{5}{20}$, $\V{6}{20}$, $\V{4}{21}$,
$\V{5}{21}$, $\V{4}{22}$, $\V{5}{22}$, $\V{6}{22}$ and $\V{5}{23}$. In $\V{6}{18}$ the upper bound
is ours and the lower bound follows from Oksanen's values \cite{oksanen} by Sch\"onhage's rule. In
$\V{6}{17}$ the upper bound is Cremer's and the lower bound follows from \cite{sea} the same way. In the other sixteen the upper
bound was already published and our part is the lower bound: Kislitsyn's formula for
$\V{3}{23}$ to $\V{3}{25}$ and $\V{4}{28}$ to $\V{4}{32}$ (Aigner claimed that the rank-3 values were
exact but did not prove it for these $n$ \cite{eusterbrock,kirk13}); Hadian and Sobel's formula for
$\V{5}{18}$ and $\V{5}{19}$; Ramanan and Hyafil's formula for
$\V{4}{19}$ and $\V{4}{20}$; and
Tang and Sun's $\V{4}{27} = 37$ with the step rule for $\V{4}{23}$ to $\V{4}{26}$. Rank 4 is now exact for every
$n \le 32$.

\paragraph{Upper bounds.} \nSearched{} of the \nCells{} cells have an upper bound found by the
strategy search, including every median from $n = 18$ to 32. The other five rest on published
results or formulas. In \nUpperLowered{} cells the bound is lower than any
published bound we know of.

\paragraph{Lower bounds.} \nLowerRaised{} are higher than before. Seven come from exhaustive
search, each with a verified refutation. The rest come from applying the rules of
Section~\ref{sec:rules} to published bounds and to those seven; three of them,
$\V{4}{20} \ge 29$, $\V{5}{20} \ge 31$ and $\V{4}{21} \ge 30$, which follow from the seven by the
step rule, were also found directly by searches that left no file.

Not all of this needed a new search. Applying all the rules of Section~\ref{sec:rules} to the
table as it stood before this work, with nothing added, already makes \nExactClosed{} cells exact
instead of \nExactBefore, and brings \nLowerByRules{} of the \nLowerRaised{} improved lower bounds
to their present values. The other \nLowerNeedSearch{} need the seven searches.

\paragraph{Limits.} Our upper bounds are limited by computing time and memory, and by a search
that is selective. For $n \ge 27$, 25 cells have bounds 7 to 9 apart. The upper bounds there are
valid, but we do not claim they are tight, and more computing time or better heuristics may lower
them.

\begin{landscape}
\begin{table}[p]
\centering
\scriptsize
\setlength{\tabcolsep}{3.5pt}
\begin{tabular}{r*{\boundsCols}{c}}
\toprule
\boundsHead
\midrule
\boundsRows
\bottomrule
\end{tabular}
\caption{Bounds on $\V{i}{n}$. A single number is an exact value; otherwise lower bound, dash,
upper bound. Bold marks a value settled, or a bound improved, by this work.}
\label{tab:bounds}
\end{table}
\end{landscape}

\section{Reproducing the results}\label{sec:repro}

The repository contains the two search programs, the verifiers, the data, the
programs that apply the rules, and the source of this paper and of the map. It is released under
the MIT license (code) and CC~BY~4.0 (data, map and paper).

\begin{itemize}
\item \textbf{The data.} The table is in two files meant to be read by people and programs alike.
  The file \texttt{data/bounds.csv} has one row per cell: the two bounds and the source of
  each. The file \texttt{data/bounds.json} has the same cells with, for each searched upper bound, the exact
  command, the number of positions in the strategy and its SHA-256, and for each lower bound the
  rule or search it comes from. Both are also ancillary files of the arXiv version of this paper.
\item \textbf{Stored strategies.} The \nStored{} strategies of up to 100{,}000 positions are in the
  repository, \positionsStored{} positions in all. The Python verifier checks all of them in
  about ten minutes on one core.
\item \textbf{Regenerated strategies.} The other \nRegenerated{} are too large to store. Each is
  regenerated by its recorded command, which is deterministic, so the reader can compare the
  SHA-256 of what they obtain with the one we recorded, and then run a verifier. The slowest
  takes about six hours to regenerate.
\item \textbf{Refutations.} One is stored; the others are regenerated the same way, each by
  its own command.
\item \textbf{One command} runs any of three levels of check: a few minutes, every strategy that
  takes under about ten minutes to regenerate, or every strategy. Each level also checks the two smallest refutations.
\end{itemize}

A table in the repository says which file and function implements each part of
Sections~\ref{sec:game} to~\ref{sec:verify}.

\section{Use of AI}

The search programs, the
verifiers, the bounds map and the first draft of nearly all of this text were written by Claude
(Anthropic), working over many sessions under the direction of the author, who set the goals,
proposed several of the ideas, chose what to pursue and reviewed the results. The interaction
between the author and the AI models was similar to how the author previously worked with
graduate students. The author has read the paper and takes responsibility for its content.

Readers may be interested to know more about how the author worked with the AI models, and which
specific models were used.
Initial work on this topic ran from February to July 2026, with Claude Opus 4.6--4.8, briefly Claude Sonnet 4.6, and,
from June, Claude Fable 5, starting from design notes written with Gemini 3. Work resumed on
22 December 2026 with Claude Opus 5.5 and 5.6. Several requests to Opus 5.6 were declined by a
safety check that took the problem to be related to cryptography, and from 23 December the work
was done with Claude Fable 5.2. Opus 5.6 wrote the first versions of the exhaustive search and
of the verifiers for strategies and refutations; Fable 5.2 wrote the strategy search, extended
the exhaustive search, rewrote the verifiers and drafted this paper. When the paper was largely complete it was reviewed, with the code and
the data, by Gemini 4 (Neon and Carbon), by OpenAI Astra 6.3 and by Claude Opus 5.6. Each found
faults and made suggestions, and the faults we confirmed were corrected: among them a flaw in
the printed answer on which our proof of Sch\"onhage's rule was modeled, two ways of making a
verifier accept a file without checking it, a miscounted figure, and several statements in this
paper that claimed more than the programs do.

\appendix

\section{Proof of Sch\"onhage's rule for \texorpdfstring{$V$}{V}}\label{app:schonhage}

Write $V_i(P)$ for the cost of finding the $i$-th largest when the partial order $P$ is already
known. We use four facts.

\begin{enumerate}
\item More knowledge never hurts: if $Q$ contains every relation of $P$ then $V_i(Q) \le V_i(P)$.
\item Call a forest \emph{allowed} if each component is a point, a pair ($a > b$), a
  ``one above two'' ($a > b$, $a > c$), or the four-element tree $a > b$, $a > c$, $c > d$. An
  allowed forest $F$ with $e(F)$ edges on $m$ elements can be forced from scratch with $e(F)$
  comparisons: a pair takes 1; the four-element tree takes 3 (two pairs, then their winners);
  ``one above two'' takes 2 (compare two, then the winner with a third; the outcome is that shape
  or a chain of three, which contains it). With fact 1, $V_i(m) \le e(F) + V_i(F)$, that is,
  $V_i(F) \ge V_i(m) - e(F)$.
\item Demotion: if $D$ is a set of elements with nothing outside $D$ below any of them, the
  adversary may announce that every element of $D$ is below every other element, the elements of $D$ keeping a fixed order consistent with what is known. For
  $i \le m - |D|$ the task is then to find the $i$-th largest of the rest, and comparisons with
  $D$ tell the algorithm nothing new.
\item Promotion: if $x$ is maximal, the adversary may announce that $x$ is the largest. For
  $i \ge 2$ the task is then to find the $(i-1)$-th largest of the rest.
\end{enumerate}

\begin{proof}[Proof of \eqref{eq:schonhage}]
The adversary keeps the known order an allowed forest $F$. Every comparison so far added one
edge, so $e(F)$ comparisons have been made. Let the next comparison be $x : y$, a pair not yet
ordered; a comparison of ordered elements is answered as known and gains nothing.

\emph{Case 1: both are a point or the top of a pair.} Answer so that the result is allowed: two
points make a pair; the top of a pair beats a point, giving ``one above two''; the tops of two
pairs give the four-element tree. Continue.

\emph{Case 2: one of them, $x$, is the root of a ``one above two'' or of a four-element tree.}
Answer $x > y$ and promote $x$. Removing $x$ deletes its two edges and the new one. What is left
is an allowed forest $F'$ on $n-1$ elements with $e(F) - 2$ edges. The total is at least
$e(F) + 1 + V_{i-1}(F') \ge e(F) + 1 + V_{i-1}(n-1) - (e(F) - 2) = V_{i-1}(n-1) + 3$.

\emph{Case 3: otherwise.} At least one of them, $y$, is not a root, and neither is a root with
two children. Answer $x > y$. If $y$ is the bottom of a pair, a lower element of a ``one above
two'', or the element $d$ of a four-element tree, demote $y$: one old edge and the new edge
disappear and the rest is allowed, so the total is at least
$e(F) + 1 + V_i(n-1) - (e(F) - 1) = V_i(n-1) + 2$. If $y$ is the element $b$ or $c$ of a
four-element tree, demote $\{b, d\}$ or $\{c, d\}$ respectively: two old edges and the new edge
disappear and a pair is left, so the total is at least
$e(F) + 1 + V_i(n-2) - (e(F) - 2) = V_i(n-2) + 3$.

Every unordered pair falls under exactly one case. The algorithm cannot stop while only case 1
has occurred: components have at most four elements and $n \ge 5$, so no element is comparable
with all the others, as the answer must be. So case 2 or 3 occurs, and the cost is at least the
smallest of the three totals. Demoting two elements needs $i \le n-2$ and promotion needs
$i \ge 2$, which is the stated range.
\end{proof}

\begin{proof}[Proof of the companion rule]
The same adversary, allowing only points and pairs. A comparison of two points makes a pair. In
any other comparison of unordered elements one element is in a pair. If one of them, $y$, is the
bottom of a pair, answer that $y$ loses and demote $y$: its pair edge and the new edge disappear,
leaving points and pairs with $e(F) - 1$ edges on $n-1$ elements, so the total is at least
$e(F) + 1 + V_i(n-1) - (e(F) - 1) = V_i(n-1) + 2$. Otherwise one of them, $x$, is the top of a
pair and the other is a point or another top: answer that $x$ wins and promote $x$, which gives
$V_{i-1}(n-1) + 2$ in the same way. The algorithm cannot finish while only points and pairs
exist, because $n \ge 3$. Demotion needs $i \le n-1$ and promotion $i \ge 2$.
\end{proof}

\paragraph{A difference from the printed answer.} The argument follows the adversary that Knuth
prints for $U$ \cite[answer to exercise 5.3.3--26]{knuth}, with one repair. In this paragraph we keep his notation, in which the rank is $t$ and $i$ is an element. His four-element
component is $f < g < h > i$ (our $d < c < a > b$), and his Case~9, a comparison $x : i$, demotes
$i$ alone and claims $2 + U_t(n-1)$. That leaves the chain $f < g < h$, which is not an allowed
component and cannot be forced with two comparisons, so the reduction is not justified. For
$t = 2$ and $n = 5$ the claim fails: build $f < g < h > i$ with three comparisons and compare
the fifth element $x$ with $i$; then compare $g$ with $x$ if $x > i$, and with $i$ otherwise. The
two largest are known after 5 comparisons,
and $2 + U_2(4) = 6$. Demoting both $i$ and $f$, as above, leaves the pair $g < h$ and gives the
term $V_t(n-2) + 3$, which is already in the minimum~(\ref{eq:schonhage}). The inequality is unaffected.

\section{The counting bound}\label{app:bound}

The bounds are Cremer's \cite{cremer}, who proves them formally. The direct argument below was
written out during an independent review of this paper. Notation is as in
Section~\ref{sec:bound}; let $f(b) = 2^b - b - 1$, so that $\Phi^*(P) = \sum_L f(b(L)) + \sum_A
2^{a(A)}$, $f(b) \ge 0$, and $2f(b-1) - f(b) = -(b-1)$ for $b \ge 1$.

\paragraph{Removing decided elements does not change the bounds.}
\begin{lemma}\label{lem:elim}
Let $H$ be the elements of $P$ with at least $i$ elements above them, $B$ those with at least
$n-i+1$ below them, $P'$ the order $P$ without $H \cup B$, and $i' = i - |B|$. Then
$V(P,i) = V(P',i')$, and $\Phi^*$ and KEY are the same for $(P,i)$ and $(P',i')$.
\end{lemma}
\begin{proof}
In every linear extension of $P$, that is, every total order consistent with it, the elements of $B$ have rank less than $i$ and those of $H$ rank
greater than $i$, so the $i$-th largest of $P$ is the $i'$-th largest of the rest. $H$ is closed
downward and $B$ upward, and no element of $B$ is below one of $H$. So any linear extension of
$P'$, with $B$ placed above it and $H$ below it, each in an order consistent with $P$, is a
linear extension of $P$. An optimal
algorithm for $P'$ therefore solves $P$. Conversely, run an algorithm for $P$ on an input
extended in this way: every comparison that involves $H \cup B$ has an answer known in advance,
so it can be answered without being asked, and this gives an algorithm for $P'$ that makes no
more comparisons. For the bounds: every up-set of $P$ of size $i-1$ or $i$ contains $B$ and
misses $H$, so it corresponds to an up-set of $P'$ of size $i'-1$ or $i'$. The bounds count the
maximal elements of the complement of an up-set $L$ of size $i-1$ and the minimal elements of an
up-set $A$ of size $i$. An element of $H$ has at least $i$ elements above it, so one of them is
outside $L$, and it is not maximal in the complement of $L$. An element of $B$ has at least
$n-i+1$ below it, so one of them is inside $A$, and it is not minimal in $A$. Since nothing
outside $H$ is below an element of $H$, and nothing outside $B$ is above an element of $B$,
removing them makes no other element maximal or minimal. So the sums have the same terms.
\end{proof}

\paragraph{The bound for every comparison at once.} The following fact lets one enumeration of
the up-sets of $P$ give $\Phi^*$ for every position that one comparison leads to
(Section~\ref{sec:exhaustive}).

\begin{lemma}\label{lem:terms}
Let $u$ and $v$ be unordered in $P$ and let $Q$ be $P$ with $u > v$ added and closed under
transitivity. An up-set $S$ of $P$ is an up-set of $Q$ unless $v \in S$ and $u \notin S$, and
$Q$ has no other up-sets. For an up-set $L$ of both, with complement $M$, $b_Q(L) = b_P(L) - 1$
if $v$ is maximal in $M$ and $u \in M$, and $b_Q(L) = b_P(L)$ otherwise. For an up-set $A$ of
both, $a_Q(A) = a_P(A) - 1$ if $u$ is minimal in $A$ and $v \in A$, and $a_Q(A) = a_P(A)$
otherwise.
\end{lemma}

\begin{proof}
The new relations are $w > z$ with $w \ge u$ and $v \ge z$. If $S$ is an up-set of $P$ and
$z \in S$ then $v \in S$; if also $u \in S$ then $w \in S$, so $S$ is an up-set of $Q$; the
converse is clear. A maximal element $x$ of $M$ stops being maximal exactly when $x \le v$ and
some $w \ge u$ lies in $M$. If $x \ne v$, maximality of $x$ puts $v$ in $L$, hence $u$ and every
such $w$ in $L$, and nothing changes. If $x = v$, some $w \ge u$ lies in $M$ exactly when
$u \in M$, because $L$ is an up-set. The statement for $A$ is the dual.
\end{proof}

\begin{lemma}\label{lem:sub}
If $u$ and $v$ are unordered in $P$, and $Q_1$, $Q_2$ are $P$ with $u<v$ and with $v<u$ added,
then $\Phi^*(P) \le \Phi^*(Q_1) + \Phi^*(Q_2)$.
\end{lemma}
\begin{proof}
By Lemma~\ref{lem:terms} every term of $\Phi^*(Q_1)$ and $\Phi^*(Q_2)$ belongs to an up-set of
$P$. For an up-set $S$ of $P$ write $\Delta(S)$ for its term in $Q_1$ plus its term in $Q_2$
minus its term in $P$, a missing term counting as zero.

For $L$ of size $i-1$ with complement $M$ and $b = b_P(L)$: if exactly one of $u, v$ is in $L$,
then $L$ survives in exactly one of $Q_1, Q_2$ with $b$ unchanged, and $\Delta(L) = 0$. If both
are in $L$, or both are in $M$ and neither is maximal in $M$, then $L$ survives in both
unchanged, and $\Delta(L) = f(b) \ge 0$. If both are in $M$ and exactly one is maximal in $M$,
then $b$ falls by one in one of $Q_1, Q_2$ and is unchanged in the other, and
$\Delta(L) = f(b-1) \ge 0$; here $b \ge 1$, because the one that is not maximal lies below a
maximal element of $M$ other than its partner. If both are maximal in $M$, then $b$ falls by one in both, and
$\Delta(L) = 2f(b-1) - f(b) = -(b-1)$.

For $A$ of size $i$ with $a = a_P(A)$, in the same way: $\Delta(A) = 0$ if exactly one of $u, v$
is in $A$; $\Delta(A) = 2^a$ if neither is in $A$, or both are and neither is minimal in $A$;
$\Delta(A) = 2^{a-1}$ if both are in $A$ and exactly one is minimal; and $\Delta(A) = 0$ if both
are minimal.

So the only negative terms are $-(b-1)$ for those $L$ with $u$ and $v$ both maximal in $M$ and
$b \ge 2$. Such an $L$ has $b-1$ other maximal elements $e$ of $M$. For each, $A = L \cup \{e\}$
is an up-set of size $i$ that contains neither $u$ nor $v$, so $\Delta(A) = 2^{a(A)}$, and $e$
is minimal in $A$. Charge one unit to $A$. A set $A$ is charged at most once for each of its
$a(A) + 1$ minimal elements, since $e$ determines $L = A \setminus \{e\}$, and
$a(A) + 1 \le 2^{a(A)}$. So the charges are covered and the total is not negative.
\end{proof}

\begin{theorem}[Cremer]
$V(P, i) \ge \lceil \lg \Phi^*(P) \rceil$.
\end{theorem}
\begin{proof}
By induction on $V(P,i)$. If it is 0, some element $x$ has $i-1$ elements above it and $n-i$
below. Then the only up-set of size $i-1$ is the set above $x$, with $b = 0$, and the only one
of size $i$ adds $x$, with $a = 0$, so $\Phi^* = 1$. Otherwise an optimal first comparison is
between unordered elements, both outcomes cost at most $V(P,i) - 1$, and by
Lemma~\ref{lem:sub} $\Phi^*(P) \le 2 \cdot 2^{V(P,i)-1}$.
\end{proof}

Recall that KEY is the largest value of $a(L \cup \{e\}) + b(L)$ over up-sets $L$ of size $i-1$
and maximal elements $e$ of the complement of $L$.

\begin{theorem}[Cremer]
$V(P, i) \ge \mathrm{KEY}(P, i)$.
\end{theorem}
\begin{proof}
Fix $L$ and $e$, let $A = L \cup \{e\}$, and take an input order consistent with $P$ in which $L$ is above $e$
and everything else below it; there is one because $L$ and $A$ are up-sets. At the end the algorithm must know that every element of $L$ is above
$e$ and every other element below. Let $x \ne e$ be minimal in $A$ under $P$. What is known at
the end follows from $P$ and the comparisons made, so there is a chain from $x$ down to $e$; its
first step goes from $x$ to an element of $A$, since everything on the chain is $e$ or above
$e$, and is not a relation of $P$ because $x$ is
minimal in $A$. So it is a comparison made, with $x$ as its larger element. Different $x$ give
different comparisons, and $e$ is itself minimal in $A$: $a(A)$ in all, each between two elements of $A$. In the same way each
maximal element $y \ne e$ of the complement of $L$ is the smaller element of a comparison made
whose larger element is $e$ or below $e$: $b(L)$ in all. The two families are disjoint, because
their larger elements lie in $L$ and outside $L$.
\end{proof}

\begin{proposition}\label{prop:rank2}
If $(P, i)$ has no element that Lemma~\ref{lem:elim} removes and $i \le 2$, then
$V(P,i) = \lceil \lg \Phi^*(P) \rceil$. By duality the same holds for $i \ge n-1$.
\end{proposition}
\begin{proof}
Reversing the order turns $(P, i)$ into a position of rank $n+1-i$ with the same $V$, and with
the same $\Phi^*$: the complement of an up-set of size $i$ becomes an up-set of size $n-i$,
so the two sums exchange their sets, each $A$ contributing $2^{a} - a - 1$ and each $L$
contributing $2^{b}$, and the total is unchanged because $\sum_A (a(A)+1) = \sum_L (b(L)+1)$,
both counting the pairs $(L, e)$ with $e$ maximal in the complement of $L$. So it is enough to
take $i \le 2$.
For $i = 1$ no element has another above it, so $P$ is $n$ unordered elements, and
$\Phi^* = (2^{n-1} - n) + n = 2^{n-1}$; $n-1$ comparisons find the largest. For $i = 2$ every
element has at most one above it, so $P$ consists of $m \ge 2$ maximal elements, the $j$-th
with $d_j \ge 0$ elements directly below it. An up-set of size 2 has $2^a = a+1$, and the sum
of $a(A)+1$ over up-sets of size 2 equals the sum of $b(L)+1$ over up-sets of size 1, as
above. So $\Phi^* = \sum_L 2^{b(L)} = \sum_j 2^{m-2+d_j}$ and
$\lceil \lg \Phi^* \rceil = m - 2 + h$ with $h = \lceil \lg \sum_j 2^{d_j} \rceil$. Since
$\sum_j 2^{-(h-d_j)} \le 1$, by Kraft's inequality there is a binary tree with the maximal elements as leaves, the
$j$-th at depth at most $h - d_j$. Run a knockout tournament for the largest on this tree:
$m-1$ comparisons. If the $j$-th wins, the second largest is the greatest of the $d_j$ elements
below it and the at most $h - d_j$ elements that lost to it directly: at most $h - 1$ more
comparisons, $m - 2 + h$ in all.
\end{proof}

\section{The strategy verifier}\label{app:verifier}

\begin{lstlisting}[language=Python]
"""Verifier for strategy files.

    python3 -I check_strategy.py FILE n i budget

prints VALID if FILE proves V_i(n) <= budget: that the i-th largest of n elements can always
be found with at most `budget` comparisons.  Otherwise it prints INVALID and the reason.
Standard library only; it shares no code with any search program.

The file has one line per position:

    id n i budget below0,below1,... | u v id_if_u>v id_if_v>u
    id n i budget below0            | solved

A position asks for the i-th largest of n elements, numbered 0 to n-1, with `budget`
comparisons left.  below[x] is a hexadecimal bit mask of the elements already known to be
smaller than element x.  A line either says the position is solved, or names two elements u
and v to compare and, for each answer, the id of the position to continue from.  Position 0
is the problem itself, with nothing known.

check_strategy.rs is a transliteration of this file into Rust, for files too large for Python.  Its
functions bit, closed, child, cols, iso, go, read and check stand for the functions of the same
names here, and its run for main; it quotes each statement of this file above the Rust that stands for it.
"""
import sys

class Invalid(Exception):
    """The file does not prove the bound."""

def require(condition, reason):
    if not condition:
        raise Invalid(reason)

def bit(mask, k):
    """Bit k of a mask: 1 if element k is in the set, else 0."""
    return mask >> k & 1

def closed(n, below):
    """Are the masks a strict partial order?

    No element is below itself, and whenever b is below a, everything below b is below a.
    """
    for a in range(n):
        if bit(below[a], a):
            return False
        for b in range(n):
            if bit(below[a], b) and below[b] & ~below[a] != 0:
                return False
    return True

def child(n, i, below, u, v):
    """The position reached from (n, i, below) when the answer is "u is larger than v".

    Returns (n, i, below) of the new position, after removing every element that can no longer be
    the one asked for and renumbering the rest in order.
    """
    # u, and everything above u, is now above v and above everything below v.
    v_and_below = below[v] | 1 << v
    below = [below[x] | v_and_below if x == u or bit(below[x], u) else below[x] for x in range(n)]

    alive = set(range(n))
    while True:
        # With at least i elements above it, an element is smaller than the i-th largest.
        small = {x for x in alive if sum(bit(below[y], x) for y in alive) >= i}
        # With at least len(alive)-i+1 elements below it, an element is larger than it.
        big = {x for x in alive if sum(bit(below[x], y) for y in alive) >= len(alive) - i + 1}
        if not small | big:
            break
        require(not small & big, "an element is both above and below the one asked for")
        alive -= small | big
        i -= len(big)   # the answer is now the (i - len(big))-th largest of the rest

    order = sorted(alive)
    new_below = [sum(1 << b for b, y in enumerate(order) if bit(below[x], y)) for x in order]
    return len(order), i, new_below

def cols(n, below):
    """A color for each element, the same for any two elements that an isomorphism could match.

    The colors only narrow the search in `iso`.  Nothing is accepted because colors agree.
    """
    above = [sum(1 << y for y in range(n) if bit(below[y], x)) for x in range(n)]
    color = [(bin(below[x]).count("1"), bin(above[x]).count("1")) for x in range(n)]
    for _ in range(3):
        color = [hash((color[x],
                        tuple(sorted(color[y] for y in range(n) if bit(below[x], y))),
                        tuple(sorted(color[y] for y in range(n) if bit(above[x], y)))))
                  for x in range(n)]
    return color

def iso(n, A, B):
    """Are the orders A and B on n elements isomorphic?

    Searches, by backtracking, for a one-to-one mapping f of the elements of A onto those of B
    under which every pair is related in A exactly as its image is in B.
    """
    ca, cb = cols(n, A), cols(n, B)
    if sorted(ca) != sorted(cb):
        return False
    # Place first the elements whose color is rarest, then those with most elements below.
    order = sorted(range(n), key=lambda x: (ca.count(ca[x]), -bin(A[x]).count("1")))
    f = {}

    def go(k):
        """Extend f to order[k], order[k+1], ...; f already maps order[0..k-1]."""
        if k == n:
            return True
        x = order[k]
        for y in range(n):
            if y in f.values() or cb[y] != ca[x]:
                continue
            if all(bit(A[x], p) == bit(B[y], q) and bit(A[p], x) == bit(B[q], y)
                   for p, q in f.items()):
                f[x] = y
                if go(k + 1):
                    return True
                del f[x]
        return False

    return go(0)

def read(filename):
    """The positions of the file, as {id: (n, i, budget, below, move)}.

    `move` is None for a solved position, else (u, v, id_if_u>v, id_if_v>u).
    """
    positions = {}
    for line in open(filename):
        head, tail = line.split("|")
        fields = head.split()
        ident = int(fields[0])
        require(ident not in positions, f"id {ident} is used twice")
        below = [int(mask, 16) for mask in fields[4].split(",")]
        move = None if tail.split() == ["solved"] else tuple(map(int, tail.split()))
        positions[ident] = (int(fields[1]), int(fields[2]), int(fields[3]), below, move)
    return positions

def check(positions, ident):
    """Check one position: it is well formed, and its move leads to the positions it names."""
    n, i, budget, below, move = positions[ident]
    require(len(below) == n and budget >= 0 and closed(n, below),
            f"position {ident} is not a strict partial order on n elements")
    if move is None:
        require(n == 1 and i == 1, f"position {ident} is marked solved but is not")
        return
    u, v, id_if_u_larger, id_if_v_larger = move
    require(0 <= u < n and 0 <= v < n and u != v,
            f"position {ident} does not compare two of its elements")
    require(budget >= 1, f"position {ident} has no comparisons left")
    require(not bit(below[u], v) and not bit(below[v], u),
            f"position {ident} compares two elements that are already ordered")
    for larger, smaller, next_id in ((u, v, id_if_u_larger), (v, u, id_if_v_larger)):
        require(next_id in positions, f"position {ident} names a position that is not in the file")
        n2, i2, budget2, below2, _ = positions[next_id]
        require(budget2 == budget - 1,
                f"position {next_id} does not have one comparison fewer than {ident}")
        n1, i1, below1 = child(n, i, below, larger, smaller)
        require((n1, i1) == (n2, i2) and iso(n1, below1, below2),
                f"position {next_id} is not what position {ident} leads to")

def main(filename, n, i, budget):
    positions = read(filename)
    require(0 in positions and positions[0][:4] == (n, i, budget, [0] * n),
            "position 0 is not the problem claimed, with nothing known")
    for ident in positions:
        check(positions, ident)
    name = filename.split("/")[-1]
    print(f"VALID: V_{i}({n}) <= {budget}   ({len(positions)} nodes, {name})")

if __name__ == "__main__":
    try:
        main(sys.argv[1], *map(int, sys.argv[2:5]))
    except (Invalid, ValueError, IndexError, TypeError) as fault:   # the last three: unreadable input
        print(f"INVALID: {fault}")
        sys.exit(1)
\end{lstlisting}

\bibliographystyle{alpha}
\bibliography{refs}

\end{document}

%% file: tables.tex
\newcommand{\nCells}{210}
\newcommand{\nExact}{85}
\newcommand{\nExactBefore}{58}
\newcommand{\nNewExact}{27}
\newcommand{\nUpperLowered}{129}
\newcommand{\nLowerRaised}{146}
\newcommand{\nImproved}{149}
\newcommand{\nOpenBoth}{116}
\newcommand{\nOpenUpperOnly}{3}
\newcommand{\nOpenLowerOnly}{3}
\newcommand{\nSearched}{205}
\newcommand{\nGiveUpOff}{32}
\newcommand{\nGiveUpOffLow}{26}

\newcommand{\newExactList}{$V_{6}(17)=29$, $V_{5}(18)=29$, $V_{6}(18)=30$, $V_{4}(19)=28$, $V_{5}(19)=30$, $V_{6}(19)=32$, $V_{4}(20)=29$, $V_{5}(20)=31$, $V_{6}(20)=33$, $V_{4}(21)=30$, $V_{5}(21)=33$, $V_{4}(22)=31$, $V_{5}(22)=34$, $V_{6}(22)=36$, $V_{3}(23)=30$, $V_{4}(23)=33$, $V_{5}(23)=35$, $V_{3}(24)=31$, $V_{4}(24)=34$, $V_{3}(25)=32$, $V_{4}(25)=35$, $V_{4}(26)=36$, $V_{4}(28)=39$, $V_{4}(29)=40$, $V_{4}(30)=41$, $V_{4}(31)=42$, $V_{4}(32)=43$}
\newcommand{\nExactClosed}{59}
\newcommand{\nLowerByRules}{85}
\newcommand{\nLowerNeedSearch}{61}
\newcommand{\nSchonhageRaised}{120}
\newcommand{\nSchonhageMax}{3}
\newcommand{\nSchonhageExact}{5}
\newcommand{\schonhageExactList}{$V_{6}(17)$, $V_{6}(18)$, $V_{6}(19)$, $V_{6}(20)$, $V_{6}(22)$}
\newcommand{\historyRows}{%
Work before 1996 & 23 &  \\
Gasarch, Kelly and Pugh 1996 & 31 & +8 \\
Oksanen 2005 & 45 & +14 \\
Dörrer et al. 2025 & 55 & +10 \\
Cremer; Tang and Sun 2026 & 58 & +3 \\
This work & 85 & +27 \\}
\newcommand{\medianRows}{%
17 & 29--31 & 30--31 & -- & 1.82 \\
18 & 30--37 & 32--33 & 4 & 1.83 \\
19 & 31--41 & 34--36 & 5 & 1.89 \\
20 & 32--46 & 35--38 & 8 & 1.90 \\
21 & 34--50 & 37--40 & 10 & 1.90 \\
22 & 36--51 & 39--42 & 9 & 1.91 \\
23 & 38--55 & 41--45 & 10 & 1.96 \\
24 & 39--56 & 42--47 & 9 & 1.96 \\
25 & 41--60 & 44--49 & 11 & 1.96 \\
26 & 43--61 & 46--51 & 10 & 1.96 \\
27 & 45--65 & 48--54 & 11 & 2.00 \\
28 & 46--66 & 49--56 & 10 & 2.00 \\
29 & 48--70 & 51--58 & 12 & 2.00 \\
30 & 50--74 & 53--61 & 13 & 2.03 \\
31 & 52--83 & 55--64 & 19 & 2.06 \\
32 & 53--88 & 56--65 & 23 & 2.03 \\}
\newcommand{\boundsCols}{14}
\newcommand{\boundsHead}{$n$ & $i=3$ & $i=4$ & $i=5$ & $i=6$ & $i=7$ & $i=8$ & $i=9$ & $i=10$ & $i=11$ & $i=12$ & $i=13$ & $i=14$ & $i=15$ & $i=16$ \\}
\newcommand{\boundsRows}{%
5 & 6 &  &  &  &  &  &  &  &  &  &  &  &  &  \\
6 & 8 &  &  &  &  &  &  &  &  &  &  &  &  &  \\
7 & 10 & 10 &  &  &  &  &  &  &  &  &  &  &  &  \\
8 & 11 & 12 &  &  &  &  &  &  &  &  &  &  &  &  \\
9 & 12 & 14 & 14 &  &  &  &  &  &  &  &  &  &  &  \\
10 & 14 & 15 & 16 &  &  &  &  &  &  &  &  &  &  &  \\
11 & 15 & 17 & 18 & 18 &  &  &  &  &  &  &  &  &  &  \\
12 & 17 & 18 & 19 & 20 &  &  &  &  &  &  &  &  &  &  \\
13 & 18 & 20 & 21 & 22 & 23 &  &  &  &  &  &  &  &  &  \\
14 & 19 & 21 & 23 & 24 & 25 &  &  &  &  &  &  &  &  &  \\
15 & 20 & 23 & 24 & 26 & 26 & 27 &  &  &  &  &  &  &  &  \\
16 & 21 & 24 & 26 & 27 & 28 & 28--29 &  &  &  &  &  &  &  &  \\
17 & 22 & 25 & 27 & \textbf{29} & 29--30 & \textbf{30}--31 & \textbf{30}--31 &  &  &  &  &  &  &  \\
18 & 24 & 26 & \textbf{29} & \textbf{30} & \textbf{31}--\textbf{32} & \textbf{31}--\textbf{33} & \textbf{32}--\textbf{33} &  &  &  &  &  &  &  \\
19 & 25 & \textbf{28} & \textbf{30} & \textbf{32} & \textbf{32}--\textbf{33} & \textbf{33}--\textbf{34} & \textbf{33}--\textbf{35} & \textbf{34}--\textbf{36} &  &  &  &  &  &  \\
20 & 26 & \textbf{29} & \textbf{31} & \textbf{33} & \textbf{34}--\textbf{35} & \textbf{34}--\textbf{36} & \textbf{35}--\textbf{37} & \textbf{35}--\textbf{38} &  &  &  &  &  &  \\
21 & 27 & \textbf{30} & \textbf{33} & \textbf{34}--\textbf{35} & \textbf{35}--\textbf{37} & \textbf{36}--\textbf{38} & \textbf{36}--\textbf{39} & \textbf{37}--\textbf{40} & \textbf{37}--\textbf{40} &  &  &  &  &  \\
22 & 28 & \textbf{31} & \textbf{34} & \textbf{36} & \textbf{37}--\textbf{38} & \textbf{37}--\textbf{40} & \textbf{38}--\textbf{41} & \textbf{38}--\textbf{42} & \textbf{39}--\textbf{42} &  &  &  &  &  \\
23 & \textbf{30} & \textbf{33} & \textbf{35} & \textbf{37}--\textbf{38} & \textbf{38}--\textbf{40} & \textbf{39}--\textbf{42} & \textbf{39}--\textbf{43} & \textbf{40}--\textbf{44} & \textbf{40}--\textbf{44} & \textbf{41}--\textbf{45} &  &  &  &  \\
24 & \textbf{31} & \textbf{34} & \textbf{36}--\textbf{37} & \textbf{38}--\textbf{39} & \textbf{40}--\textbf{41} & \textbf{40}--\textbf{43} & \textbf{41}--\textbf{44} & \textbf{41}--\textbf{45} & \textbf{42}--\textbf{46} & \textbf{42}--\textbf{47} &  &  &  &  \\
25 & \textbf{32} & \textbf{35} & \textbf{37}--\textbf{38} & \textbf{39}--\textbf{41} & \textbf{41}--\textbf{43} & \textbf{42}--\textbf{45} & \textbf{42}--\textbf{46} & \textbf{43}--\textbf{47} & \textbf{43}--\textbf{48} & \textbf{44}--\textbf{49} & \textbf{44}--\textbf{49} &  &  &  \\
26 & 33 & \textbf{36} & \textbf{38}--\textbf{39} & \textbf{40}--\textbf{42} & \textbf{42}--\textbf{44} & \textbf{43}--\textbf{46} & \textbf{44}--\textbf{48} & \textbf{44}--\textbf{49} & \textbf{45}--\textbf{50} & \textbf{45}--\textbf{51} & \textbf{46}--\textbf{51} &  &  &  \\
27 & 34 & 37 & \textbf{39}--\textbf{41} & \textbf{41}--\textbf{43} & \textbf{43}--\textbf{46} & \textbf{45}--\textbf{48} & \textbf{45}--\textbf{50} & \textbf{46}--\textbf{51} & \textbf{46}--\textbf{52} & \textbf{47}--\textbf{53} & \textbf{47}--\textbf{54} & \textbf{48}--\textbf{54} &  &  \\
28 & 35 & \textbf{39} & 40--\textbf{42} & \textbf{42}--\textbf{45} & \textbf{44}--\textbf{47} & \textbf{46}--\textbf{49} & \textbf{47}--\textbf{51} & \textbf{47}--\textbf{53} & \textbf{48}--\textbf{54} & \textbf{48}--\textbf{55} & \textbf{49}--\textbf{55} & \textbf{49}--\textbf{56} &  &  \\
29 & 36 & \textbf{40} & \textbf{42}--\textbf{43} & 43--\textbf{46} & \textbf{45}--\textbf{48} & \textbf{47}--\textbf{51} & \textbf{48}--\textbf{53} & \textbf{49}--\textbf{55} & \textbf{49}--\textbf{56} & \textbf{50}--\textbf{57} & \textbf{50}--\textbf{58} & \textbf{51}--\textbf{58} & \textbf{51}--\textbf{58} &  \\
30 & 37 & \textbf{41} & \textbf{43}--\textbf{44} & \textbf{45}--\textbf{47} & 46--\textbf{50} & \textbf{48}--\textbf{52} & \textbf{50}--\textbf{54} & \textbf{50}--\textbf{56} & \textbf{51}--\textbf{58} & \textbf{51}--\textbf{59} & \textbf{52}--\textbf{60} & \textbf{52}--\textbf{60} & \textbf{53}--\textbf{61} &  \\
31 & 38 & \textbf{42} & \textbf{44}--46 & \textbf{46}--\textbf{49} & \textbf{48}--\textbf{51} & \textbf{49}--\textbf{54} & \textbf{51}--\textbf{56} & \textbf{52}--\textbf{58} & \textbf{52}--\textbf{60} & \textbf{53}--\textbf{61} & \textbf{53}--\textbf{62} & \textbf{54}--\textbf{62} & \textbf{54}--\textbf{63} & \textbf{55}--\textbf{64} \\
32 & 39 & \textbf{43} & 45--47 & \textbf{47}--\textbf{50} & \textbf{49}--\textbf{53} & \textbf{51}--\textbf{55} & \textbf{52}--\textbf{57} & \textbf{53}--\textbf{59} & \textbf{54}--\textbf{61} & \textbf{54}--\textbf{62} & \textbf{55}--\textbf{63} & \textbf{55}--\textbf{64} & \textbf{56}--\textbf{65} & \textbf{56}--\textbf{65} \\}
\newcommand{\nStored}{151}
\newcommand{\nRegenerated}{54}
\newcommand{\cpuHoursAll}{39}
\newcommand{\positionsStored}{1{,}293{,}714}
\newcommand{\largestRows}{%
$V_{16}(31) \le 64$ & 78{,}151{,}034 & 1.6 \\
$V_{15}(31) \le 63$ & 65{,}471{,}024 & 3.9 \\
$V_{16}(32) \le 65$ & 33{,}066{,}379 & 3.1 \\
$V_{14}(31) \le 62$ & 28{,}027{,}655 & 5.3 \\
$V_{15}(30) \le 61$ & 21{,}307{,}750 & 0.5 \\
$V_{13}(31) \le 62$ & 18{,}205{,}476 & 0.5 \\
$V_{15}(32) \le 65$ & 16{,}926{,}838 & 0.5 \\
$V_{15}(29) \le 58$ & 14{,}197{,}732 & 5.0 \\}